\documentclass[aps,pre,reprint,amsmath,amssymb,letterpaper,nofootinbib]{revtex4-2}
\usepackage[T1]{fontenc}
\usepackage[utf8]{inputenc}
\usepackage{lmodern,microtype,tikz}
\usepackage{hyperref}
\definecolor{ink}{HTML}{18374D}
\definecolor{teal}{HTML}{00665F}
\definecolor{warm}{HTML}{A64112}
\hypersetup{colorlinks=true,urlcolor=teal,linkcolor=teal,citecolor=teal,
 pdfauthor={Thomas Sch\"urmann},
 pdftitle={Sharp asymptotic bound on the critical temperature of planar Ising ferromagnets}}
\newtheorem{thm}{Theorem}
\newtheorem{lemma}{Lemma}
\newcommand{\E}{\mathrm e}
\newcommand{\Tc}{T_{\mathrm c}}
\newcommand{\atan}{\arctan}
\newcommand{\sech}{\operatorname{sech}}
\newcommand{\av}[1]{\langle #1\rangle}
\newcommand{\doiLink}[2]{\href{https://doi.org/#1}{#2}}
\newcommand{\topic}[1]{\par\noindent\textit{#1.}\enspace}
\allowdisplaybreaks[1]
\begin{document}
\title{Sharp asymptotic bound on the critical temperature of planar Ising ferromagnets}
\author{Thomas Sch\"urmann}
\affiliation{D\"usseldorf, Germany}
\begin{abstract}
How high can the ordering temperature of a planar Ising ferromagnet be
if each spin has at most $q$ neighbors? For uniform exchange $J>0$ and
zero field, we prove that the supremum of $\Tc/J$ over doubly periodic
polygonal lattices is $\sqrt{\E q}\,[1+o(1)]$ as $q\to\infty$, with no
restriction on the growth of the unit cell. The sharp coefficient
$\sqrt{\E}$ originates in the susceptibility of a one-dimensional Ising
chain. Connecting the neighbors shared by two spins into a chain and
recursively reinforcing its bonds yields the matching lower bound.
We establish optimality by proving uniform exponential decay of free
correlations on arbitrary finite simple plane graphs of maximum degree
at most $q$ for every fixed $T/(J\sqrt q)>\sqrt{\E}$ and sufficiently
large $q$. At $q=192$, an explicit periodic face-to-face triangulation
has a higher critical temperature than the Apollonian lattice of the
same maximum degree, disproving the conjectured universal upper bound.
\end{abstract}
\maketitle
\setlength{\abovedisplayskip}{6.5pt plus 2pt minus 1pt}
\setlength{\belowdisplayskip}{6.5pt plus 2pt minus 1pt}
\setlength{\abovedisplayshortskip}{0pt plus 2pt}
\setlength{\belowdisplayshortskip}{3pt plus 2pt minus 1pt}

\section{Introduction and main result}\label{intro}
A planar lattice can have a small mean coordination and still contain
spins with many common neighbors. Each common neighbor transmits an
interaction of order $(J/T)^2$ at high temperature. Correlations among
these intermediate spins can amplify their combined effect. How much
amplification is possible if no spin has more than $q$ neighbors?

Joseph and Boettcher~\cite{JB} derived an upper bound on $\Tc/J$
with leading term $2q/\pi$. Joseph, Walsh, and Boettcher~\cite{JWB}
then constructed families by iteratively subdividing all triangular
faces. Their critical temperatures grow logarithmically with the
maximum degree. They conjectured that the curve through the
Apollonian values bounds $\Tc$ from above for all periodic
tessellations of the Euclidean plane.

Wierman's construction for bond percolation~\cite{Wierman}
suggests another way to use the triangular faces. Koteck\'y,
Salas, and Sokal~\cite{KSS} noted its implications for ferromagnetic
Potts models. We use this construction to disprove the conjecture
even for face-to-face triangulations. The logarithmic growth
derived in Ref.~\cite{JWB} for the families studied there is unaffected.

The order of growth of the supremum follows from earlier bounds.
For a finite simple planar graph of maximum degree at most $q$,
the spectral radius of the adjacency matrix $A$ satisfies
$\rho(A)\le\sqrt{8q}+O(1)$~\cite{DM}. The high-temperature
expansion bounds a free correlation at distance $d$ by a sum
over simple paths~\cite{Saade}. Counting all walks gives the bound
$b^d/(1-b)$ for $b=\rho(A)\tanh(J/T)<1$, hence exponential
decay for fixed $q(J/T)^2<1/8$ and large $q$. Wierman's
graphs give $\Tc/J$ of order $\sqrt q$ from below.
Our aim is to determine the sharp coefficient.

We take the zero-field Hamiltonian
\begin{equation}
 {\cal H}=-J\sum_{\{s,t\}\in E(G)}\sigma_s\sigma_t,\quad
 \sigma_s=\pm1,\quad K=J/T,
 \label{ham}
\end{equation}
with $J>0$ and $k_B=1$. Let $\mathcal P_q$ consist of connected
simple plane lattices of maximum degree at most $q$, invariant under
two independent translations, with a finite quotient. Edges are
straight segments meeting only at shared endpoints. The faces are
bounded by simple, possibly nonconvex polygons. Two faces may share
a boundary path of several edges. The tiling need not be face to face.
Define
\begin{equation}
 \begin{aligned}
 \Tc(G)&=\sup\big(\{0\}\cup\{T>0:m_s^+(J/T)>0\}\big),\\
 M(q)&=\sup_{G\in\mathcal P_q}\Tc(G)/J ,
 \end{aligned}\label{max}
\end{equation}
where $m_s^+$ is the infimum over all finite volumes containing $s$
of the magnetization at $s$ with exterior spins fixed to plus. Positivity is independent of $s$
by connectivity and the Griffiths inequalities~\cite{Griffiths,ks}.
Indeed, at adjacent sites $s,t$ these give
$m_t^+\ge \tanh(K)m_s^+$. The integer $q$ bounds only the degree.
Neither the number of spins in a unit cell nor the translation
lengths are fixed as $q$ increases.

\begin{thm}\label{main}
Fix $0<P<1/\E$. There are $c>0$ and $q_0$, depending only on $P$,
such that for $q\ge q_0$ every finite simple straight-line plane graph of maximum
degree at most $q$ satisfies, at $K=\sqrt{P/q}$ with free boundary,
\begin{equation}
 \av{\sigma_s\sigma_t}_G\le \exp[-c\,d_G(s,t)] .
 \label{decay}
\end{equation}
Here $d_G$ is graph distance, infinite for disconnected pairs. For periodic polygonal lattices,
\begin{equation}
 \boxed{\displaystyle \lim_{q\to\infty}\frac{M(q)}{\sqrt q}=\sqrt{\E}.}
 \label{limit}
\end{equation}
\end{thm}

The estimate~\eqref{decay} is uniform even when the unit cell grows.
We take the thermodynamic limit separately for each lattice.
Both conclusions of Theorem~\ref{main} have been verified in
Lean~4~\cite{SM}.

\topic{Origin of the coefficient}
Write $P=qK^2$. Independent common neighbors give the $\sqrt q$
scale (Sec.~\ref{counter}). Along a chain with effective coupling
$y/2$, the zero-field response per spin to a dimensionless field
is $\E^y$ in the infinite-chain limit. Reinforcing the chain bonds
recursively leads to the map $y\mapsto P\E^y$ (Sec.~\ref{lower}).
Its fixed points merge at $y=1$, $P=1/\E$. At that point the
response is $\E$. The central step in the upper bound is to recover
this same factor for a general planar network
(Secs.~\ref{strategy}--\ref{finish}).

\section{Common neighbors and the Apollonian bound}\label{counter}

Each round of Apollonian subdivision adds a spin in every triangular
face and joins it to the corners. Starting from the triangular lattice,
$j$ rounds give $\mathcal A_j$ of maximum degree $q=6\cdot 2^j$.
At these degrees the conjectured bound $\Tc^*(q)$ of Ref.~\cite{JWB} equals
$\Tc(\mathcal A_j)$, with no interpolation.

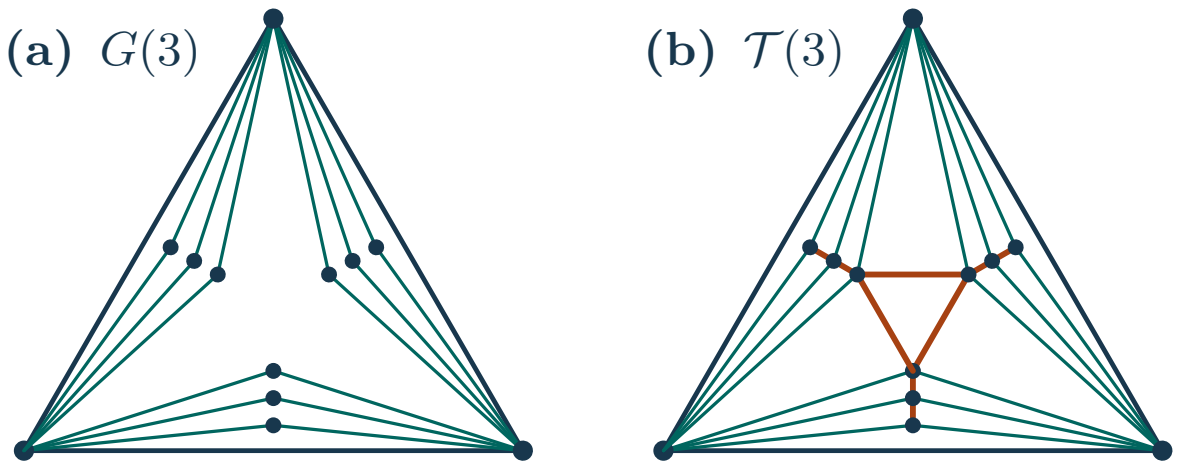
\begin{figure}[t]
\centering
\begin{tikzpicture}[x=1cm,y=1cm,line cap=round,line join=round]
\foreach \shiftX/\panel/\panelmath in {0/a/{G(3)},4.23/b/{\mathcal T(3)}}{
 \begin{scope}[xshift=\shiftX cm]
 \node[anchor=west,font=\small,ink] at (-1.90,1.68)
  {\textbf{(\panel)}\enspace $\panelmath$};
 \foreach \ang in {0,120,240}{
  \begin{scope}[rotate=\ang]
   \draw[ink,line width=.9pt] (-1.65,-.952628)--(1.65,-.952628);
   \foreach \y in {-.785,-.605,-.425}{
    \draw[teal,line width=.61pt] (-1.65,-.952628)--(0,\y)--(1.65,-.952628);}
   \ifdim\shiftX pt>0pt
    \draw[warm,line width=1.1pt] (0,-.785)--(0,-.425)--(.368061,.2125);
   \fi
   \foreach \y in {-.785,-.605,-.425}{\fill[ink] (0,\y) circle(1.5pt);}
   \fill[ink] (-1.65,-.952628) circle(1.9pt);
  \end{scope}}
 \end{scope}}
\end{tikzpicture}
\caption{\label{fig:tri}Wierman's constructions $G(3)$ and $\mathcal T(3)$~\cite{Wierman}
in an upward triangular face. (a) The endpoints of each side share
three new neighbors. (b) The heavy bonds link them along the medians
and close the inner triangle. All bonds have exchange $J$.
TikZ code prepared with AI assistance.}
\end{figure}

\topic{Competing lattices}
Retain every edge of the triangular lattice. In each upward face put
$k$ sites near each side, along its median, and join them to both ends
of that side. This gives Wierman's $G(k)$~\cite{Wierman}.
The extra bonds in Fig.~\ref{fig:tri}(b) complete a periodic
face-to-face triangulation $\mathcal T(k)$. Each old edge belongs
to one upward face. The original sites have degree $6(k+1)$,
and new sites have degree at most five. By the Griffiths inequalities,
$\Tc(\mathcal T(k))\ge\Tc(G(k))$.

\topic{Tracing out the new spins}
Set $x=\exp(2K)$. The triangular lattice orders for
$x>\sqrt3$, with $K_\triangle=(\log3)/4$~\cite{CDC}.
In $G(k)$ each new spin contributes a factor $\cosh(2K)$
to the ratio of weights for equal and opposite endpoints.
Including the original bond gives the reduced variable
\[
 X_k(x)=x\left(\frac{x+x^{-1}}{2}\right)^k.
\]
For an Apollonian step a face spin contributes $2\cosh(3K)$
for three equal corners and $2\cosh K$ otherwise. This adds
$\tfrac14\log[\cosh(3K)/\cosh K]$ to each coupling on the face.
Each edge borders two faces, so one step gives~\cite{JWB}
\[
 F(x)=x\,\frac{\cosh(3K)}{\cosh K}=x^2-x+1.
\]
Appendix~\ref{criticality} shows that the reductions preserve
both plus ordering and the free-energy criterion~\cite{CDC,AU}.

\topic{An exact test at $q=192$}
For $j=5$ and $k=31$ the maximum degrees agree. At $x=13/11$,
\[
 F^{\circ5}(x)<\frac53<\sqrt3<\frac95<X_{31}(x).
\]
Indeed, successive upper bounds for the iterates of the increasing
map $F$ are $1.215$, $1.262$, $1.331$, $1.441$, and $1.636$.
The first three binomial terms in $x(1+2/143)^{31}$ give
$31175/17303>9/5$. The strict inequalities persist on an open
interval, so
\[
 \Tc(\mathcal A_5)<\Tc(G(31))\le\Tc(\mathcal T(31)).
\]
In units of $J$ the three temperatures are $11.3794$, $12.5774$,
and $13.3964$ to four decimal places~\cite{SM}. Independent intermediate
spins already suffice to disprove the conjecture.

\topic{What the chain adds}
At $q=96$, $\Tc(G(15))$ falls below the Apollonian value.
Joining consecutive sites on each median raises the critical
temperature above that value even before the inner triangles
are closed. Section~S1 of the Supplemental Material~\cite{SM}
proves both inequalities.

For independent intermediate spins the coupling
$K_{\rm eff}=K+(k/2)\log\cosh(2K)$ tends to $P/6$ at fixed
$P=6(k+1)K^2$. Thus
\[
 \lim_{k\to\infty}
 \frac{\Tc(G(k))}{J\sqrt{6(k+1)}}=\frac{1}{\sqrt{6K_\triangle}}
 \simeq 0.779 .
\]
How far can correlations along a chain raise this coefficient?

\begin{figure*}[t]
\centering
\begin{tikzpicture}[x=1cm,y=1cm,line cap=round,line join=round,
 panel/.style={anchor=west,font=\sffamily\footnotesize\bfseries,ink,inner sep=0pt},
 leg/.style={anchor=west,font=\footnotesize,inner sep=1.5pt}]
\foreach \p/\offset/\titletext in {1/0/{(a) Independent sites},2/3.88/{(b) Chain},3/7.76/{(c) Reinforcement}}{
  \begin{scope}[xshift=\offset cm]
  \node[panel] at (-1.55,2.95) {\titletext};
  \draw[ink,line width=1pt] (-1.55,0)--(1.55,0);
  \foreach \h in {.36,1.88,2.46}{
    \draw[teal,line width=.73pt] (-1.55,0)--(0,\h)--(1.55,0);}
  \ifnum\p>1
    \draw[warm,line width=1.25pt] (0,.36)--(0,2.46);
  \fi
  \ifnum\p=3
   \foreach \xx in {-.245,-.49}{
     \draw[ink,line width=.83pt] (0,.36)--(\xx,1.12)--(0,1.88);}
   \draw[warm,line width=1.2pt] (-.245,1.12)--(-.49,1.12);
   \foreach \xx in {-.245,-.49}{\fill[warm] (\xx,1.12) circle (1.8pt);}
  \fi
  \foreach \h in {.36,1.88,2.46}{\fill[ink] (0,\h) circle (1.85pt);}
  \foreach \xx/\name in {-1.55/A,1.55/B}{
   \fill[ink] (\xx,0) circle (2.05pt) node[below=1.5pt,font=\footnotesize] {$\name$};}
  \end{scope}}
\begin{scope}[xshift=10.4cm]
 \node[panel] at (-.3,2.95) {(d) Fixed points};
 \begin{scope}[x=1.44cm,y=1.08cm]
 \draw[->,ink,thin] (0,0)--(2.26,0) node[below,font=\footnotesize] {$y$};
 \draw[->,ink,thin] (0,0)--(0,2.48);
 \foreach \i in {1,2}{
  \draw[ink,thin] (\i,0)--(\i,-.06) node[below,font=\footnotesize] {$\i$};
  \draw[ink,thin] (0,\i)--(-.04,\i) node[left,font=\footnotesize] {$\i$};}
 \node[below left,font=\footnotesize,inner sep=2pt] at (0,0) {$0$};
 \draw[black!38,densely dotted] (0,1)--(1,1)--(1,0);
 \draw[black!60,line width=.7pt] (0,0)--(2.1,2.1);
 \begin{scope}
  \clip (0,0) rectangle (2.1,2.32);
  \draw[warm,dashed,line width=.95pt] plot[domain=0:1.55,samples=60] (\x,{.5*exp(\x)});
  \draw[ink,line width=1.1pt] plot[domain=0:1.85,samples=80] (\x,{exp(\x-1)});
  \draw[teal,dash pattern=on 1.5pt off 1.5pt,line width=1.05pt]
       plot[domain=0:2.1,samples=80] (\x,{.3*exp(\x)});
 \end{scope}
 \fill[white] (1,1) circle (2.6pt);
 \fill[ink] (1,1) circle (1.85pt);
 \end{scope}
 \node[leg] at (3.4,2.35) {$f_P(y)=P\E^y$};
 \draw[warm,dashed,line width=.95pt] (3.47,1.83)--(3.96,1.83) node[leg] {$P=0.5$};
 \draw[ink,line width=1.1pt] (3.47,1.35)--(3.96,1.35) node[leg] {$P=1/\E$};
 \draw[teal,dash pattern=on 1.5pt off 1.5pt,line width=1.05pt] (3.47,.87)--(3.96,.87) node[leg] {$P=0.3$};
 \draw[black!60,line width=.7pt] (3.47,.39)--(3.96,.39) node[leg] {$y$};
\end{scope}
\end{tikzpicture}
\caption{\label{fig:chain}Amplification at fixed terminal degree.
(a) Three intermediate spins transmit the interaction between $A$ and $B$ independently
when the endpoints are fixed. (b) Bonds along the median correlate their responses.
(c) Two new common neighbors reinforce one chain edge. In the lattice construction
every chain edge is treated this way, leaving the degrees of $A$ and $B$ unchanged.
(d) The limiting recursion~\eqref{iteration} has two fixed points below $P=1/\E$.
At the threshold the curve is tangent to the diagonal at $(1,1)$. Above it no fixed point remains.
TikZ code prepared with AI assistance.}
\end{figure*}
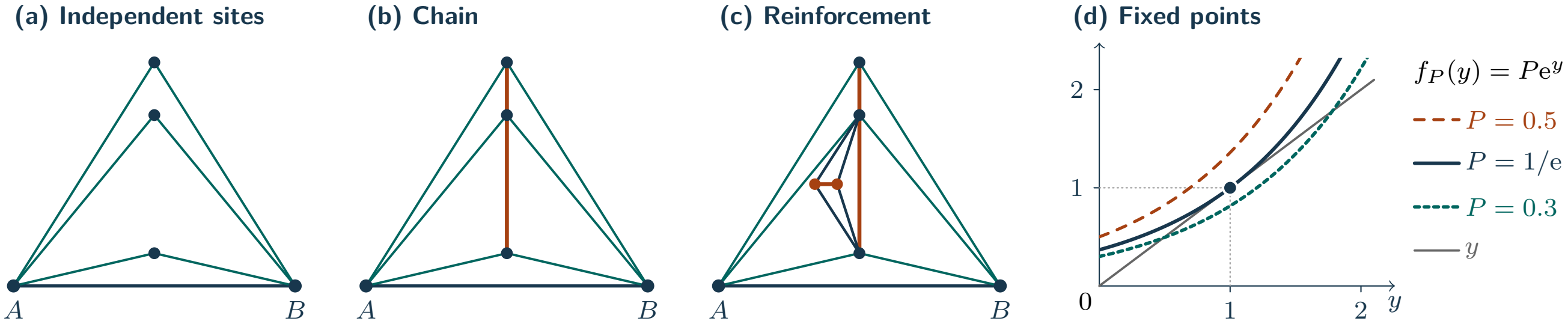

\section{Chain amplification and the sharp lower bound}\label{lower}
Fix $P>1/\E$ and $K=\sqrt{P/q}$. We construct an ordered
lattice in $\mathcal P_q$ for every sufficiently large $q$.
We extend the construction of $B(15)$ in Sec.~S1 to larger degrees.
We keep the chains along the medians and leave out
the inner triangles so that each original edge can be treated
separately. The next step is to reinforce the bonds \emph{within}
each chain, as in Fig.~\ref{fig:chain}.

\topic{Geometry}
On every edge of the triangular lattice retain the edge and join its
endpoints to each of $n_0=\lfloor(q-6)/6\rfloor$ new sites. Join
consecutive new sites to form a chain. Repeat on each new chain edge
for $j$ rounds, using $n=\lfloor(q-4)/2\rfloor$ new sites each time.
Only chain edges undergo the next round. The degree is at most
$6(1+n_0)$ at old sites and $4+2n$ otherwise.

At each round choose thin triangles based on the selected edges,
inside incident faces and with pairwise disjoint interiors. This
can be done periodically by choosing a side for each edge orbit
and sufficiently small base angles, since there are finitely many
orbits at each round. Place the new sites along the open median in
order from the base. The new edges cut off triangles and replace the
base on the remaining face boundary by the two edges through the
last site. This preserves simple polygonal faces.

\topic{Amplification along a chain}
Consider a chain of $N$ new spins. After summing out all deeper
layers, let $y/2$ be the coupling on each chain edge. Equal terminal
spins induce a field of magnitude $2K$ on the chain. For opposite
spins the field vanishes.

The direct bond contributes $2K$ to the log ratio of the
weights for equal and opposite terminals.

Let $Y_N$ be twice the effective terminal coupling. The chain
contribution to the log ratio is
\begin{equation}
 Y_N-2K=\log\Big\langle \exp\Big(2K\sum_{i=1}^N\sigma_i\Big)
                       \Big\rangle_{0,y}.
 \label{gain}
\end{equation}
The average is for the free chain at zero field and coupling $y/2$.
Successive conditioning gives correlations $r^{|i-j|}$ with
$r=\tanh(y/2)$. The second moment of the spin sum on $b$ sites is
\[
 S_b(y)=\sum_{i,j=1}^b r^{|i-j|}=b\E^y+O(1),
\]
uniformly for bounded $y\ge0$. In particular, the dimensionless
susceptibility per site of the infinite chain is
\[
  \chi(y)=\lim_{b\to\infty}\frac{S_b(y)}b
  =1+2\sum_{d\ge1}r^d=\frac{1+r}{1-r}=\E^y.
\]
We now show that this linear response determines the gain in
Eq.~\eqref{gain} even when the chain length grows proportionally
to $q$.

Take $b=\lfloor q^{1/3}\rfloor$. Cutting the chain into $b$-site
blocks and discarding the remainder can only decrease $Y_N$ by
the Griffiths inequalities. Spin reversal and $\cosh t\ge1+t^2/2$
bound the contribution of each block from below. The finite-volume estimate~\eqref{eff} of Sec.~\ref{finite}
with both terminal vectors equal to $K$ at each site gives the upper
bound. Hence
\begin{equation}
 \Big\lfloor\frac Nb\Big\rfloor\log[1+2K^2 S_b(y)]
 \le Y_N-2K\le 2K^2 S_N(y).
 \label{block}
\end{equation}
If $N/q\to\alpha>0$ and $y\to u\ge0$, then
$2K^2S_b(y)\le2K^2 b^2\to0$ and $b\lfloor N/b\rfloor/q\to\alpha$.
Both bounds tend to $2\alpha P\E^u$ since $S_b(y)/b\to\E^u$
and $\log(1+t)\sim t$ at zero.

\topic{Iteration at fixed depth}
Write $Y_N(y)$ for the output in \eqref{gain} at the given $K$.
For fixed $q$ set $y_{0,q}=2K$ and $y_{j+1,q}=Y_n(y_{j,q})$.
Since $n/q\to1/2$, the preceding limit implies by induction
that $y_{j,q}\to y_j$ at every fixed depth, where
\begin{equation}
 y_0=0,\qquad y_{j+1}=P\E^{y_j}.
 \label{iteration}
\end{equation}
The outer round has $n_0/q\to1/6$, so the effective coupling
$H=Y_{n_0}(y_{j,q})/2$ on the triangular lattice tends to
$P\E^{y_j}/6$. The factor of two converts the log weight ratio
back to the coupling.
The iterates increase and have no finite fixed point, since
$\max_{y\ge0}y\E^{-y}=1/\E<P$. The diagonal and the curve $P\E^y$ touch at $y=1$ when $P=1/\E$
[Fig.~\ref{fig:chain}(d)]. For the present $P>1/\E$, the iterates
therefore grow without bound.

\topic{Ordering}
For fixed $P>1/\E$ choose a finite $j$ with
$P\E^{y_j}/6>K_\triangle$. The strict inequality gives
$H>K_\triangle$ for every sufficiently large $q$.

Fix such a $q$ and an original site $s$. For each triangular-lattice
box $B_R$ about $s$, let $\Lambda_R$ consist of its sites and all
internal spins of decorations on edges touching $B_R$. Fix the
exterior spins to plus. Exact summation of the decorations gives
\[
 m_{\Lambda_R}^{+,\mathrm{dec}}(s;K)
 =m_{B_R}^{+,\triangle}(s;H)
 \ge m_\triangle^+(H)>0 .
\]
This lower bound is independent of $R$. The plus mean decreases
under enlargement by conditioning on the additional spins and
using field monotonicity. Since $\Lambda_R$ eventually contains every
finite set, the limiting mean equals the infimum over all finite
volumes containing $s$ and is strictly positive.

Consequently $M(q)\ge\sqrt{q/P}$ for all sufficiently large $q$.
We first choose the depth at fixed $P$, then let $q\to\infty$.
Taking $P\downarrow1/\E$ yields
\[
 \liminf_{q\to\infty}\frac{M(q)}{\sqrt q}\ge\sqrt{\E}.
\]

\section{Strategy of the upper bound}\label{strategy}
Can a more complicated arrangement of neighbors outperform
the chain? To exclude this possibility, we work at fixed
$P<1/\E$ on an arbitrary finite simple plane graph.
It suffices to prove a uniform decay estimate. On a periodic
lattice the number of spins in a ball grows at most quadratically,
so exponential decay will suppress the effect of a distant plus boundary.

Planarity enters in two ways. If no pair shares
many neighbors, we can control the response to a field by assigning
a weight to each end of every edge. The key constraint is local.
At each site the sum of certain angles computed from these weights
must be less than $\pi/2$.

\begin{figure}[t]
\centering
\begin{tikzpicture}[x=1cm,y=1cm,line cap=round,line join=round,
 every node/.style={font=\small},frameedge/.style={ink,line width=.9pt},
 extra/.style={warm,line width=1.05pt,dash pattern=on 2.4pt off 1.4pt}]
\foreach \x/\panelletter/\panelname in {0/a/Strip,4.36/b/Replacement}{
 \begin{scope}[xshift=\x cm]
 \node[anchor=west,font=\footnotesize\sffamily\bfseries,ink] at (-.29,1.56)
  {(\panelletter)\enspace\panelname};
 \coordinate (A) at (0,0);
 \coordinate (B) at (3.22,0);
 \coordinate (u) at (1.61,1.04);
 \coordinate (v) at (1.61,-1.04);
 \draw[frameedge] (A)--(u)--(B)--(v)--cycle;
 \ifdim\x pt=0pt
  \foreach \y in {-.52,0,.52}{
    \draw[teal,line width=.62pt] (A)--(1.61,\y)--(B);}
  \draw[teal,line width=.8pt] (u)--(v);
  \foreach \y in {-.52,0,.52}{\fill[teal] (1.61,\y) circle(1.7pt);}
 \else
  \draw[warm,line width=1.35pt] (A)--(B);
  \draw[extra] (A) to[bend right=13] (u) to[bend right=13] (B)
                to[bend right=13] (v) to[bend right=13] (A);
  \node[font=\footnotesize,text=warm] at (1.61,.26) {$h_{AB}$};
 \fi
 \foreach \p/\where in {A/left,B/right,u/above,v/below}{
  \fill[ink] (\p) circle(2.1pt);
  \node[\where,inner sep=3.3pt] at (\p) {$\p$};}
 \end{scope}}
\draw[->,ink,line width=.85pt] (3.70,0)--(3.90,0);
\end{tikzpicture}
\caption{\label{fig:strip}Strip reduction. (a) The paths through $u$ and $v$
enclose a strip between $A$ and $B$. The three interior sites
may also form a chain. (b) The rim edges remain. A diagonal and
four rim increments (dashed) give an upper bound on correlations
between surviving spins.
TikZ code prepared with AI assistance.}
\end{figure}
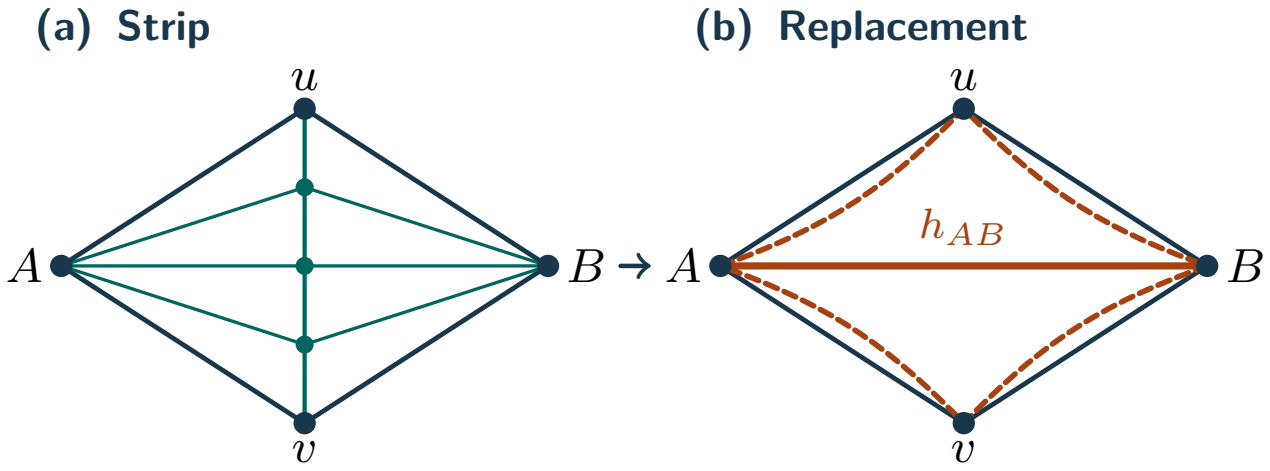

When two sites $A,B$ share many neighbors, the two-edge paths
between them occur in cyclic order. We select a strip of these
paths and sum out its interior (Fig.~\ref{fig:strip}). The exact
weight on the four corners includes a four-spin term. We replace
this weight by pair interactions that can only increase the
correlations of the surviving spins. The diagonal $AB$ accounts
for the main response. Small increases along the rim absorb
the remaining effects.

The challenge is to repeat this comparison on a graph of
arbitrary size. We assign a cost to each interaction at each
of its endpoints. The total cost at a site must never increase.
The response factor $\E$ from Sec.~\ref{lower} sets the cost
of the diagonal. The strict inequality $\E P<1$ leaves enough
room for the rim. Lemma~\ref{lem:network} formulates the bound
that survives each reduction. Sections~\ref{sharp} and~\ref{strip}
prove it by treating the two cases above.

\section{Correlation estimates and weighted probes}\label{finite}
All dimensionless pair interactions $H_e$ are nonnegative,
including those added in a reduction. Write $C_{ij}=\av{\sigma_i\sigma_j}$
for free zero-field correlations, with $C_{ii}=1$. We allow parallel
interactions and discard loops and zero terms. Appendices~\ref{dssproof} and~\ref{pairproof} give finite proofs of the estimates.

\topic{Response to fields}
In a finite ferromagnet write $m_i(f)$ for the mean at field $f$.
For arbitrary $f$ and $g\ge0$, Ding, Song, and Sun~\cite{dss} give
\begin{equation}
 0\le \tfrac12[m_i(f+g)-m_i(f-g)]\le m_i(g)\le\sum_j C_{ij}g_j.
 \label{field}
\end{equation}
For two terminals delete both and write $h,g\ge0$ for the vectors of
their incident interactions to the remaining sites. Their effective
coupling $H_{\rm eff}$ is the coefficient of their spin product in the
logarithm of the marginal weight. With $C$ computed in the remaining
graph at zero field,
\begin{equation}
 0\le H_{\rm eff}\le H_{\rm direct}+h^{\mathsf T} Cg .          \label{eff}
\end{equation}
Indeed, for the remaining partition function $Z$ the derivative of
$\log Z(f+th+g)-\log Z(f+th-g)$ lies between $0$ and $2h^{\mathsf T} Cg$
by \eqref{field}. Integrate from $-1$ to $1$ and divide by four.
Thus \eqref{eff} also holds when other spins are fixed to arbitrary signs,
provided they too are deleted in computing $C$.

\topic{From a susceptibility to two groups of bonds}
Suppose both terminals are coupled with strength $K$ to the same
$N$ sites and to no other interior sites. At zero field,
\[
 h^{\mathsf T} Cg
 =K^2\sum_{i,j=1}^N C_{ij}
 =K^2\operatorname{Var}_0\Big(\sum_{i=1}^N\sigma_i\Big).
\]
For a chain, this is precisely the response used in Eq.~\eqref{block}.
For a general interior we need to allow the two sets of neighbors
and the interaction strengths to differ. Removing a terminal
leaves a group of open bond ends. We call each such end a
\emph{probe}. Its weight records the strength of the removed bond.

\topic{Weighted probes}
Let $I,O$ be two groups of probes in a finite plane network, with probe $i$ attached at $v_i$. Require that the two groups can be joined
to two distinct new vertices in the same plane drawing, one vertex per group. Repeated sites are
allowed. Assign every old incidence, including probes, a factor $d_i>0$.
We assign it the angle $\atan d_i^2$, which depends only on the chosen factor and is independent of the drawing. Suppose the sum at each old vertex is below
$\pi/2$ and a real function $z$ on these vertices satisfies
\[
  \tanh H_e\,\exp|z(v)-z(w)|\le d_{v,e}d_{w,e}\qquad(e=vw).
\]
For $h_i\ge0$, put $A_L=\sum_{i\in L}h_i^2/d_i^2$ and
$z_i=z(v_i)$. Then
\begin{equation}
 \mathcal C_z(I,O):=\sum_{i\in I,j\in O}h_i h_j\E^{z_j-z_i} C_{v_i v_j}
 \le \sqrt{A_I A_O}.
 \label{probe}
\end{equation}
Appendix~\ref{pairproof} proves this directly by sums over edge subsets
and signs attached to corners (see also Refs.~\cite{Lis,cck}). With one probe in each
group, the new vertices are leaves and the two sites can lie anywhere.

The potential $z$ serves two purposes. Choosing it proportional
to distance gives correlation decay. Choosing it to increase across
a strip suppresses the interaction between its far ends. We will
also need a sharp estimate at $z=0$ for the diagonal.

\section{Stability under local reductions}\label{costs}
Fix $0<P<1/\E$, $K=\sqrt{P/q}$ and
\[
 U=(1+\E P)/2,\qquad m=\lceil\sqrt q\rceil,\qquad D=m^{1/4}.
\]
Then $\sqrt P<U<1$.
The bound $U>\E P$ covers the diagonal. The gap $1-U$ provides
the margin in the angle estimates.
We assign costs $x,y>0$ to the two ends of each interaction.
The total cost at a vertex is at most $U$. A plane network has two
kinds of terms.
\begin{itemize}
\item Ordinary edges form a simple graph. Each carries interaction
$K$ and costs $U/q$ at each endpoint.
\item An added term with costs $x,y$ must satisfy
\[
 0\le H\le\min\{\sqrt{xy},Dx,Dy\}.
\]
The geometric mean controls the angles. The linear bounds
limit the strength at each endpoint separately.
\end{itemize}
Represent each adjacent pair by one arc in the drawing. Combine added terms there by summing
their interactions and costs, which preserves the bounds by
Cauchy--Schwarz. For angle estimates draw the ordinary and added term
as parallel copies of the arc. Ordinary edges retain their straight-line drawing.

\topic{Two types of probes}
In the strip calculation, the original bonds at $A$ and $B$ all have
weight $K$. We mark these probes to keep the sharp factor $\E$.
For the other probes a larger constant will suffice because their
contributions are small or decay across the strip.

\begin{lemma}[Weighted response]\label{lem:network}
Take two groups satisfying the drawing condition of Sec.~\ref{finite}, with nonnegative weights and at most two probes per
group per site. Within each group $L$ one may mark a subset $M_L$
of at most $Dm$ probes, at most one per site, all of the same weight
in that group. There exist $\lambda,\kappa>0$ and $q_0$, depending
only on $P$, such that for every $q\ge q_0$
\begin{equation}
 \begin{aligned}
 \mathcal C_z(I,O)&\le\sqrt{B_I B_O},\\
 B_L&=\E\sum_{i\in M_L} h_i^2+\kappa^{-1}\sum_{i\in L\setminus M_L} h_i^2
 \end{aligned}
 \label{claim}
\end{equation}
whenever $|\Delta z|\le\lambda$ on ordinary edges and
$|\Delta z|\le2\lambda$ on added edges.
\end{lemma}

For example, with $N\le Dm$ common sites as in Sec.~\ref{finite},
mark all the probes at both terminals. When the drawing condition
holds, Eq.~\eqref{claim} at $z=0$ bounds the response by $\E NK^2$.
This is the estimate needed for the leading part of the diagonal.

\topic{Why the factor $\E$ appears}
Consider an open chain of $N=m$ sites with only added edges,
each with $H=x=y=U/2$. Place a marked unit probe from each group
at every site and take $z=0$. The two external vertices can be
placed on opposite sides of the chain. The cost at an interior
site is $U$ and $N\le Dm$. With $r=\tanh(U/2)$ the correlation
at separation $d$ is $r^d$. Thus
\begin{align*}
 \frac{\mathcal C_0(I,O)}{N}
 &=1+2\sum_{d=1}^{N-1}(1-d/N)r^d\\
 &\longrightarrow (1+r)/(1-r)=\E^U.
\end{align*}
Equation~\eqref{claim} bounds this response per site by $\E$.
Taking $q\to\infty$ first and then $P\uparrow1/\E$ gives $U\uparrow1$.
No smaller constant works uniformly up to the threshold. In the
limiting chain the two probe angles and the two interaction angles
at each interior site use exactly the available angle,
\[
 2\atan(1/\E)+2\atan[\tanh(1/2)]=\pi/2 .
\]
We use this identity in Sec.~\ref{sharp}.

\topic{Induction for Lemma~\ref{lem:network}}
At fixed $q$ we prove \eqref{claim} by strong induction on the
number of network vertices, excluding the two external vertices.
We allow all admissible probe groups, marks, and potentials at
once. Empty groups give a zero left side. If the graph is sparse
the angle estimate suffices. Otherwise we apply the induction
hypothesis twice, first inside a strip and then to the smaller
graph obtained by replacing its interior.

\topic{Sparse case}
Call a network \emph{sparse} if no pair of distinct vertices has more than $\delta q$ common
ordinary neighbors, for a sufficiently small fixed $\delta>0$.
In a sparse network we can orient all but a remainder of maximum degree
$O(\delta q)$ of the ordinary edges with outdegree at most one. A prescribed set of $o(q)$
vertices can be exempted from outgoing edges.
For every set $S$, write $d_S(w)$ for the number of ordinary neighbors
of $w$ in $S$. We have
\[
 \sum_{w:\ d_S(w)\ge2} d_S(w)\le(12+6\delta q)|S|.
\]
Vertices in $S$ contribute at most $6|S|$ by planarity. If $r$ outside vertices have $S$-degree at least three,
their contribution $L$ obeys $3r\le L\le 2(|S|+r)$ by bipartite
planarity, hence $L\le6|S|$. Suppressing those of $S$-degree two gives at most $3|S|$
different pairs with multiplicities at most $\delta q$.

Starting with all sites, repeatedly remove from $S$ a vertex $v$
with at most $12+6\delta q$ neighbors $w$ satisfying $d_S(w)\ge2$.
The sum above guarantees such a $v$. Once the removal order is fixed,
each nonexempt vertex directs an edge to the last of its original
ordinary neighbors, if any. Resolve mutual choices arbitrarily.
Any neighbor $w$ of $v$ missed by these choices was exempt or had
$d_S(w)\ge2$ when $v$ was removed. Thus for an exempt set of size $s_0=o(q)$
the maximum degree of the remainder is at most
$12+6\delta q+s_0\le8\delta q$ for fixed $\delta$ and large $q$.

We call $d_i^2$ the tangent of an incidence. On the edges selected
in this first orientation use tangent $.6$ at the tail and
$\tanh^2 K/.6<.614\,U/q$ at the head, since $P/U<1/\E$.
Orient the remainder separately by successively removing vertices
of degree at most five and directing edges outward. Use tangents
$\sqrt\delta$ at tails and $\tanh^2 K/\sqrt\delta$ at heads.
As $\atan t\le t$ for $t\ge0$, the total angle from the remainder
at a site is at most
\[
 5\sqrt\delta+8\delta q\,K^2/\sqrt\delta=(5+8P)\sqrt\delta.
\]

\section{Sparse networks and angle bounds}\label{sharp}
We now prove Lemma~\ref{lem:network} for sparse networks.
The orientations above control ordinary edges, and the costs
control added interactions. Where the two probe groups meet, we
must keep the total angle below $\pi/2$ while controlling the sum
of cotangents in each group.
For now consider only marked probes and use only added edges when
counting neighbors.
A \emph{pin} carries a marked probe from each group. Any vertex has at most two pin neighbors, since three would form a $K_{3,3}$
with it and the two new vertices. Call a singly probed site with two pin
neighbors \emph{special}. For a pin $v$ and group $L$ let $k_L(v)$ count
its special neighbors of that group. Then $k_L(v)\le2$. Indeed,
contract all other pins into the opposite new vertex along their
probes. Each of the $k_L(v)$ sites is adjacent to that contracted
vertex, to $v$ and to the new vertex of $L$. Three would give a
nonplanar $K_{3,3}$.

\topic{Probe angles}
Set $a=\atan(1/\E)$. Give the probe of group $L$ at a pin $v$ angle
$a-.015k_L(v)$, a special probe angle $\pi/2-1.18$, and every other
probe angle $a$.
By convexity of cotangent on $(0,\pi/2)$,
\[
 \cot(a-.015k)\le\E+\tfrac k2\,[\cot(a-.03)-\E]\qquad(0\le k\le2).
\]
Now $\sum_v k_L(v)$ is twice the number of special sites of group $L$,
and $\cot(a-.03)+\tan(1.18)<3+2.43<2\E$. Thus the sum of cotangents
for the marked probes in each group is at most $\E|M_L|$.

\topic{Angles for added edges}
Put $t=\tanh(1/2)$, $\phi=\atan t$, $\rho=\sech 1$ and
$\beta=\phi-\rho/2>0$. We allocate angles according to the endpoints so that the
product of their tangents is at least $\tanh^2 H$.
\begin{itemize}
\item Between pins assign $\beta+\rho x$ and $\beta+\rho y$.
Indeed $h(x)=t+(1-t^2)(x-1/2)$ is a positive affine majorant
of $\tanh x$ by concavity, with positive intercept since $\sinh 1>1$.
Thus $h(x)h(y)\ge h(\sqrt{xy})^2$. The tangent line to $\atan h(x)$
at $1/2$ is $\beta+\rho x$, proving the product condition.
\item Between nonpins assign $x,y$, since $\tan x\tan y\ge xy\ge\tanh^2 H$.
\item On an edge from a pin of cost $x$ to a nonpin of cost $y$, assign $\rho x$
at the pin, adding $.015$ if the nonpin is special. At the other end use the smallest angle
satisfying the product condition. This is at most $y+.18$ in the
nonspecial case and $y+.09$ in the special case, as proved in Appendix~\ref{mixed}.
\end{itemize}

\topic{Total angle at a site}
Exempt from the first orientation all sites with marked probes and all
nonpins requiring angle above $.01$ on a mixed edge. The required
angle is at most $H^2/(\rho x)\le D^2 x/\rho$. Summing this bound
over all mixed edges costs at most $D^2 U/\rho$ per pin. With at most
$Dm$ pins and $2Dm$ marked probes, the exempt set has size
$O(D^3m)=O(q^{7/8})=o(q)$.

\begin{table}[t]
\caption{\label{tab:angles}Upper bounds on the sum of incidence angles
before adding the remainder and unmarked probes or applying the
exponential weight. All four bounds are strictly below $\pi/2$.}
\begin{ruledtabular}
\begin{tabular}{lc}
Site & Upper bound\\ \hline
Pin & $\pi/2-\rho(1-U)$\\
Special site & $\pi/2-(1-U)$\\
Other exempt site & $\max\{a+1+.18,\,1+.36\}$\\
Nonexempt site & $1+.02+\atan(.6)$
\end{tabular}
\end{ruledtabular}
\end{table}

At the head of an edge in the first orientation the angle is at
most $.614$ times its cost, with $.614<\rho$. At a pin, the $.015$
increments cancel the probe deductions. Including at most two
pin neighbors, the total is bounded by
\[
 2a+2\beta+\rho U=\pi/2-\rho(1-U)
\]
since $2a+2\phi=\pi/2$. At a special site the bound is
$\pi/2-1.18+U+2(.09)$. Any other exempt site with a marked probe
has at most one pin neighbor. Without a marked probe it has at most
two. A nonexempt site uses at most $.02$ on mixed edges and has
at most one outgoing edge in the first orientation.
Table~\ref{tab:angles} collects the bounds.

\topic{Order of choices}
Let $\eta>0$ be the smallest gap between the entries of
Table~\ref{tab:angles} and $\pi/2$. It depends only on $P$.
Choose positive $\delta,\kappa,\lambda$ so that
\begin{align*}
 (5+8P)\sqrt\delta &<\eta/3,\qquad 4\kappa<\eta/3,\\
 (\E^{2\lambda}-1)\pi/2&<\eta/3 .
\end{align*}
The first allowance covers the remainder for sufficiently large $q$.
Use tangent $\kappa$ for each of the at most four unmarked probes
at a site. Finally multiply each internal factor $d_i$ by $\E^\lambda$.
This covers $|\Delta z|\le2\lambda$ and fits the last allowance
since $\atan(ct)\le c\atan t$ for $c\ge1$ and $t\ge0$.
The marked weights are constant in each group. The cotangent
bound therefore gives $A_L\le B_L$, and \eqref{probe} proves
\eqref{claim} in the sparse case. The same choices apply
throughout the induction.

\section{Reduction of dense networks}\label{strip}
We turn to the second branch of the induction. First we use
Lemma~\ref{lem:network} inside the strip in Fig.~\ref{fig:strip}
to estimate the interactions among its four corners. We then
apply the same lemma on the smaller graph in panel (b).
Both applications involve fewer sites than the original network.

\topic{Choosing the strip}
If the network is not sparse, take $A,B$ with $k>\delta q$ common
ordinary neighbors. Work in a plane drawing including both external
probe vertices. The $k$ two-edge paths are cyclically ordered.
Take $m$ consecutive paths through $u=w_1,\ldots,w_m=v$. The first
and last bound a strip. Require its open interior to avoid infinity,
the two external vertices and any direct $AB$ edge. All external
probes then survive, since their arcs cannot cross the rim.

Let $c_i$ be the sum of the costs at $A,B$ in the closed sector
between paths $i$ and $i+1$, counting each boundary arc in both
adjacent sectors. The cyclic sum is at most $4U$.
We may choose our strip so that
\begin{equation}
 \sum_{i=1}^{m-1}\big(m^{-1}+\E^{-2\lambda(i-1)}
                     +\E^{-2\lambda(m-1-i)}\big)c_i=O(q^{-1}).
 \label{window}
\end{equation}
Indeed, summing over all starts gives at most
$4U(1+2/(1-\E^{-2\lambda}))$, while the exclusions cost only $O(m)$
starts. Each excluded point lies in just one open sector,
and a direct $AB$ arc, when present, stays within a single sector.
At least $\delta q-O(m)$ admissible starts remain. Averaging over
them proves \eqref{window}. All implicit constants depend only on $P$.

Keep every term with both endpoints outside the open strip,
including all rim terms. The network to be summed out consists of
the interior vertices, their mutual interactions and their links to
the four corners. Write $a_0,b_0,s_u,s_v$ for its respective
costs at $A,B,u,v$. The $m-2$ internal paths give a lower bound,
while the term $m^{-1}$ in \eqref{window} gives the upper bound
\[
 \frac{(m-2)U}{q}\le a_0,b_0\le\sum_{i=1}^{m-1} c_i
 \le C\,\frac{m}{q}.
\]
Thus $a_0/b_0$ and its reciprocal are bounded, and both
$D^2a_0$ and $D^2b_0$ are $O(m^{-1/2})$.

\topic{Four spins}
Writing $\sigma_{ij}=\sigma_i\sigma_j$, spin reversal gives the logarithm
of the marginal weight up to a constant as
\[
 h_{AB}\sigma_{AB}+h_{uv}\sigma_{uv}
 +\sum_{\substack{i=A,B\\j=u,v}}h_{ij}\sigma_{ij}
 +\ell\,\sigma_{AB}\sigma_{uv}.
\]
For every pair $i,j$ both conditional couplings $h_{ij}\pm\ell$ lie
between zero and the right side of \eqref{eff} with \emph{all four}
corners deleted. Indeed, fixing the other two corner spins turns
the four-spin term into a pair term of either sign and induces
fields on the interior spins. The field estimate is uniform in
these fields. In particular $h_{ij}\ge|\ell|$. We can now apply
the induction hypothesis to the interior graph left after deleting
the four corners. For any two corners, their bonds into the interior give
two groups of probes, which we call stubs. Restoring those corners
in the drawing verifies the drawing condition. Each group uses a
site at most twice. The interior network has no direct corner interaction.
An intermediate path separates $u$ from $v$ within the strip,
so even a preexisting $uv$ edge has to run outside.

\topic{The diagonal}
Fix $\E P/U<\gamma<1$. Use $z=0$, take the stub interactions as
weights and mark exactly the ordinary stubs at $A,B$.
Their counts $n_A,n_B$ are $O(m)\le Dm$ for large $q$ and each
marked weight is $K$. Write $B_A$ for the quantity $B_L$ in Eq.~\eqref{claim}
for the group at $A$. The added stubs have total interaction at
most $Da_0$, so
\[
 B_A\le\E K^2 n_A+\kappa^{-1} D^2 a_0^2
 \le(\E P/U+O(m^{-1/2}))a_0\le\gamma a_0
\]
since $Un_A/q\le a_0$ and $\kappa$ is fixed. Similarly at $B$.
Thus \eqref{eff} gives $h_{AB}\le\gamma\sqrt{a_0 b_0}$.
After erasing the interior we can put $h_{AB}$ on the diagonal at
costs $\gamma a_0,\gamma b_0$. Their ratio stays bounded, so the two
linear bounds hold since $D\to\infty$.

\topic{The rim}
Adding a second diagonal $uv$ would cross $AB$ inside the strip.
The distance between the ends $u,v$ lets us absorb this coupling
and the four-spin interaction into small increments along the rim.
Put $\xi_j=\min\{s_j,\sqrt{s_j/q}\}$ for $j=u,v$. Both kinds of stubs
satisfy $H^2\le x$ and $H\le\sqrt q\,x$ at terminal cost $x$ for large
$q$. Hence the sum of squared interactions from $j$ is at most
$\min\{s_j,qs_j^2\}=q\xi_j^2$.
Give vertices in open gap $i$ and the site $w_i$ height $i$.
After deletion of the corners each edge spans at most one level.
For unmarked stubs, apply Eq.~\eqref{claim} to weights
$h_i\E^{z(v_i)}$ and $g_j\E^{-z(v_j)}$. The exponentials cancel
on the left, giving
\[
 h^{\mathsf T} Cg
 \le\kappa^{-1}\|h\E^z\|_2\,\|g\E^{-z}\|_2 .
\]
Here repeated stubs have separate entries in the norms and common-site
weights are summed on the left. Take $z$ equal to $\lambda$ times
height, with the first group at the lower end.
The $u$ stubs end at heights at most $2$, the $v$ stubs at heights at
least $m-1$, and the $A$ stubs in closed gap $i$ at heights at least $i$.
Consequently
\begin{align*}
 h_{uv}+|\ell|&\le \kappa^{-1}q\E^{-\lambda(m-3)}\xi_u\xi_v,\\
 h_{Au}&\le C_0\sqrt q\,\xi_u
       \left(\sum_{i=1}^{m-1}\E^{-2\lambda(i-1)}c_i\right)^{1/2}
       =O(\xi_u)
\end{align*}
by \eqref{window}. Interchanging terminals or reversing the height
gives $h_{ij}=O(\xi_j)$ for the four rim pairs.

Retain the rim. On each rim edge $ij$, $i=A,B$, $j=u,v$, add
$H=h_{ij}+\xi_j$ at costs $X=(1-\gamma)a_0/2$ or
$(1-\gamma)b_0/2$ at the terminal and $Y=s_j/2$ at its side site.
Omit zero terms. Since $\xi_j\le s_j$, $\xi_j\le1/\sqrt q$ and
$\xi_j^2\le s_j/q$, we have $H=O(\min(X,Y))$ and
$H^2=O(XY/m)$. Thus every term fits and no total cost increases.

\topic{Comparison}
Put $x=\xi_u$ and $y=\xi_v$. The ratio of the replacement
weight to the exact marginal weight, up to a positive constant, is
\begin{align*}
 &\exp(x\sigma_{Bu})\,
 \exp\big((x/2)\sigma_{Au}+y\sigma_{Av}-h_{uv}\sigma_{uv}\big)\\
 &\qquad\times
 \exp\big((x/2)\sigma_{Au}+y\sigma_{Bv}-\ell\,\sigma_{AB}\sigma_{uv}\big).
\end{align*}
For two signs $S,T$ the expansion of $\exp(aS+bT-cST)$ has nonnegative
coefficients if $a,b\ge0$ and $\tanh c\le\tanh a\tanh b$.
Indeed, writing $p,r,w$ for the three hyperbolic tangents, the normalized
coefficients are $1-prw,p-rw,r-pw,pr-w$. For $0\le t\le1$ we have $\tanh t\ge t/2$. Thus
$h_{uv}+|\ell|\le xy/8$ suffices for both applications. This holds
for all sufficiently large $q$ because
$\kappa^{-1}q\E^{-\lambda(m-3)}\to0$. If $xy=0$, both coefficients
vanish. No sign assumption on $\ell$ is needed.

Denote the displayed ratio by $R$. It is a nonnegative linear
combination of spin products on the surviving sites. For any
such spin product $f$ the second Griffiths
inequality~\cite{Griffiths,ks} gives
\[
 \av f_{\rm new}-\av f_{\rm old}
 =\frac{\operatorname{Cov}_{\rm old}(f,R)}{\av R_{\rm old}}\ge0 .
\]
Here the covariance is taken in the original pairwise ferromagnet,
before summation over the interior. This permits the use of
Griffiths' inequality even when the marginal has $\ell<0$.
For completeness, the covariance of spin products $f,g$ is half the
expectation of $(f(\sigma)-f(\tau))(g(\sigma)-g(\tau))$ in two copies.
Put $s=(\sigma+\tau)/2$, $t=(\sigma-\tau)/2$. Each difference expands
with nonnegative coefficients, as does the weight with exponent
$2\sum H_{ij}(s_is_j+t_it_j)$. Under the uniform base measure monomials
have nonnegative averages by independent sign symmetries.
Thus the comparison incurs no error at any step.

Draw the new diagonal in the empty strip, or use an existing $AB$ arc.
The original function $z$ of \eqref{claim} remains admissible since the
diagonal spans two ordinary edges, and each rim increment lies on one.
The replacement graph has at least $m-2$ fewer vertices, with all
original probes and their marks unchanged. Applying \eqref{claim}
there proves it in the old graph by the comparison, closing the
induction. After fixing $\delta,\kappa,\lambda$ in
Sec.~\ref{sharp}, we fixed $\gamma$ strictly between $\E P/U$
and 1. All lower bounds on $q$ can therefore be imposed at once,
independently of the network size and the depth of the induction.

\section{The thermodynamic upper bound}\label{finish}
With ordinary edges alone, take distinct connected $s,t$ at distance
$d$. A marked unit probe at each site and $z(v)=\lambda d_G(s,v)$
on their component give $C_{st}\le\E^{1-\lambda d}$ by \eqref{claim}.
Also delete $s,t$ and take their stubs as unmarked probes of weight $K$
at $z=0$. By \eqref{eff} and \eqref{claim},
\[
 C_{st}\le\tanh(K+qK^2/\kappa)\le\tanh(1+P/\kappa)=:r_0<1 .
\]
Taking the geometric mean with exponents $\theta,1-\theta$ such that
$\E^\theta r_0^{1-\theta}=1$ gives \eqref{decay} with $c=\theta\lambda$.
For $s=t$ we have equality, while spins in different components are independent.

For a fixed periodic lattice take the induced graph ball of radius $R$
about $s$. Fixing the exterior spins to plus adds fields at most $qK$
on its outer layer. The ball contains $O_G((R+1)^2)$ vertices because
each step has bounded cell displacement and the quotient is finite.
Equations \eqref{field} and \eqref{decay} give
\[
  0\le m_s^+(R)\le C_G qK(R+1)^2\exp(-cR)\longrightarrow0 .
\]
This holds for each lattice separately, with the same threshold for
$q$. Monotonicity in the coupling follows by the spin-product comparison
above with a common extra spin representing plus fields. Hence
$M(q)\le\sqrt{q/P}$ for all sufficiently large $q$. Letting $P\uparrow1/\E$
gives a limsup at most $\sqrt{\E}$. The matching liminf in
Sec.~\ref{lower} proves Eq.~\eqref{limit} and completes
Theorem~\ref{main}.

\section{Discussion and outlook}
The maximum and the mean coordination numbers play strikingly
different roles in planar Ising ferromagnets. Although planarity
limits the mean coordination number to six, the ordering temperature
can grow without bound as the maximum degree increases.

Independent intermediate spins already produce the $\sqrt q$ scale.
Correlations among them determine the sharp coefficient. At the
tangency in Fig.~\ref{fig:chain}(d), the susceptibility per spin of
the effective chain is $\E$. The same factor controls the leading
contribution to the response bound in Lemma~\ref{lem:network}.
The recursive construction and the universal upper bound therefore
meet at $P=1/\E$.

What does magnetic order look like on this temperature scale?
Let $\overline m^+$ denote the mean spontaneous magnetization over a
unit cell. Conditioning on the neighbors of $s$ gives
\[
 0\le m_s^+(K)\le\tanh(K\deg s)\le K\deg s.
\]
On a sufficiently large toroidal quotient, Euler's formula and the
minimum face size of three imply $\overline{\deg}\le6$. Hence,
at $K=\sqrt{P/q}$,
\[
 0\le\overline m^+\le 6\sqrt{P/q}\longrightarrow0 .
\]
For each fixed $P>1/\E$, Sec.~\ref{lower} provides ordered lattices
for all sufficiently large $q$. Their mean spontaneous magnetization
per spin nevertheless tends to zero as $q$ increases. We take the
thermodynamic limit separately for each lattice.

The reinforcement depth may grow as $P\downarrow1/\E$.
The behavior at $P=1/\E$ and the identification of maximizing
lattices at fixed $q$ remain beyond the present analysis.

A further question concerns the role of local geometry. The
face-to-face triangulation $\mathcal T(31)$ already disproves the
Apollonian conjecture. The recursive construction of Sec.~\ref{lower},
however, permits two faces to meet only at the endpoints of a
reinforced edge [Fig.~\ref{fig:chain}(c)]. Theorem~\ref{main} provides
the same upper bound for face-to-face lattices. How does imposing
this additional geometric constraint affect the sharp asymptotic
coefficient?

\section*{Verification and disclosures}
\topic{Formal verification}
Lean~4 verifies both parts of Theorem~\ref{main} and separately
checks the rational inequalities at $q=192$ and $96$~\cite{SM}.
The geometric reductions appear in Sec.~\ref{counter},
Appendix~\ref{criticality}, and Sec.~S1.

\smallskip\topic{Data Availability}
The ancillary ZIP file on arXiv contains the Lean proofs,
scripts, and verification logs. See Sec.~S2~\cite{SM} for instructions.

\smallskip\topic{Conflicts of Interest}
The author declares none.

\smallskip\topic{AI Use Disclosure}
At the author's direction, OpenAI ChatGPT and Codex (GPT-6)
assisted with the literature review, derivations, Lean formalization,
numerical checks, TikZ code, and drafting and revising the article
and Supplemental Material. The author personally checked
the derivations, figures, and numerical results.

\appendix

\section{Ordering and the free-energy singularity}\label{criticality}
For the reductions of Sec.~\ref{counter}, a convenient exhaustion
preserves the marginal on the original spins at every step.
Start with a triangular-lattice box with exterior spins fixed to plus.
For $G(k)$ and the chain graph $B(15)$ of Sec.~S1, include all intermediate spins on edges touching the box.
For an Apollonian step include all new spins in faces touching it.
Build successive enlarged boxes in chronological order and trace
out the generations in reverse order. At any fixed depth these
volumes exhaust the lattice. For $B(15)$ the chains are independent
conditional on the original spins and can be summed out edge by edge.

For the free-energy criterion of Ref.~\cite{JWB}, consider first
the completed triangulation.
Summing over the interior of an upward triangle
of $\mathcal T(k)$, including its sides, gives by symmetry
\[
 A(K)\exp[H(K)(\sigma_1\sigma_2+\sigma_2\sigma_3+\sigma_3\sigma_1)] .
\]
Both functions are analytic and $A>0$. Removing the side
interactions leaves a three-spin marginal with coupling $H-K$.
Its pair correlation $(\E^{4(H-K)}-1)/(\E^{4(H-K)}+3)$ is
nondecreasing in $K$ by the Griffiths inequalities, so $H'(K)\ge1$.

Write $p=\lim |V|^{-1}\log Z$ for the dimensionless pressure
per spin. On compatible tori there is one upward face per original
site, with $3k$ internal spins per face. Each original edge belongs
to exactly one such face. Multiplying the face weights gives
\[
 p_{\mathcal T(k)}(K)
 =\frac{\log A(K)+p_\triangle(H(K))}{1+3k}.
\]
Since $H$ has a local analytic inverse, the triangular-lattice
singularity at $H=K_\triangle$ is preserved~\cite{CDC,AU}.
For a box with plus boundary, include the internal spins of
every upward face meeting the box. Tracing them out gives the triangular plus state
on the original sites in the limit. The singularity therefore
coincides with the onset of plus order. The same argument applies
to the other reductions since $F'(x),X_k'(x),X_B'(x)>0$ for
$x>1$, the last by Eq.~(S2).

For $G(k)$ and for each Apollonian step the corresponding
normalization is a product of positive analytic factors. The
pressure is again the sum of an analytic term and a positive
constant times the reduced pressure.

\section{An odds proof of the field estimate}\label{dssproof}
Here is a finite proof of \eqref{field} following the induction of
Ding, Song, and Sun~\cite{dss}. For output $o$ denote the half-difference
by $F$ and its zero-background counterpart by $B$. For all outputs
and backgrounds simultaneously, induct lexicographically on the
number of spins and the support size of $g$. For nonnegativity change one field at a time. The probability of
$\sigma_i=+1$ increases with its field. The difference between the conditional
means at $\sigma_i=+1$ and $-1$ is nonnegative by the smaller graph
with perturbation $(H_{ij})_{j\ne i}$. For $o=i$ the difference is two.

The upper bound $F\le B$ is immediate at $g=0$. Otherwise choose
$i$ with $g_i=t>0$. At $t=0$ let $L$ be the odds of $\sigma_i=+1$
in the first law, $M$ the odds of $\sigma_i=-1$ in the second law,
and $R$ their common value for zero background. Changing the background
at $i$ multiplies $L,M$ by $\lambda,\lambda^{-1}$ for any $\lambda>0$.
The support induction at output $i$ gives $LM\le R^2$ by setting
$\lambda=R/L$ to match the first probability to its zero-background value.
The second then cannot exceed its own zero-background value.

Write $a=\exp(2t)$. By conditioning at $i$, for some $b,c\ge0$,
\[
 F(t)=F(\infty)-\frac b{1+aL}-\frac c{1+aM}.
\]
The three constants are independent of $t$ and of the background at
$i$. The endpoint $F(\infty)\le B(\infty)$ follows by deleting $i$
and adding its incident couplings to the remaining perturbation,
or directly if $o=i$. Put $\alpha=(1+R)/(1+aR)$. Choose $\lambda>0$
such that
\[
 \lambda\ge\alpha a-(1-\alpha)/L,\qquad
 \lambda^{-1}\ge\alpha a-(1-\alpha)/M .
\]
This is possible since the two lower bounds sum to at most two by
$1/L+1/M\ge2/R$. If both are positive their product is at most one.
These inequalities give $1+\lambda L\ge\alpha(1+aL)$ and
$1+M/\lambda\ge\alpha(1+aM)$. Thus, using the shifted background at zero,
$F(t)\le(1-\alpha)F(\infty)+\alpha F_{\lambda}(0)
\le (1-\alpha)B(\infty)+\alpha B(0)=B(t)$, the last identity following
from the same conditioning formula at $L=M=R$.
Finally add the nonnegative fields one at a time. Each increment is
at most $2m_o((g_j/2)\mathbf e_j)=2C_{oj}\tanh(g_j/2)\le C_{oj}g_j$
by the proved inequality at the midpoint. This proves \eqref{field}.

\section{Proof of the weighted probe bound}\label{pairproof}
Join the probes to their two new vertices $p_I,p_O$. Call the old edges
physical and write $t_e=\tanh H_e$. For edge sets $D$, let $\partial D$
be the set of odd vertices. For physical sets alone put
$Z_F=\sum_{\partial D=F}\prod_{e\in D}t_e$. Expanding each Boltzmann
factor as $\cosh H_e(1+t_e\sigma_{vw})$ and summing the spins gives
$Z_{\{v\}\triangle\{w\}}=Z_\varnothing C_{vw}$, including $v=w$.

At each old vertex $v$ take all sets $D$ with $\partial D=\{p_I,v\}$
containing exactly one probe $b\in I$ and no probe in $O$. Give them
weight
\[
 w(D)=h_b\E^{-z(v_b)}\prod_{e\in D\ {\rm physical}}t_e .
\]
Choose a reference point next to $p_O$. Number the incidences at $v$
cyclically from a cut. Fix one path for all $D$ from the reference point to the cut,
avoiding vertices and crossing edges transversely. Continue it around
$v$ once, crossing the incidences in order. Write $\epsilon_i(D)$ for
$(-1)$ to the number of crossings of $D$ up to the corner before
incidence $i$. For an even set the sign depends only on the final
face, since such a set splits into simple cycles and each cycle separates
the plane. Also $\epsilon_i(D)\epsilon_i(D')=\epsilon_i(D\triangle D')$.

\topic{Local inequality}
Put $U_i=\sum_D\epsilon_i(D)w(D)$, with $U_{n+1}=-U_1$ after the
$n$ incidences by odd parity at $v$. Define
\begin{align*}
 X_i&=\frac{U_i-U_{i+1}}{2d_i}
    =\frac1{d_i}\sum_{D\ni i}\epsilon_i(D)w(D),\\
 Y_i&=d_i\frac{U_i+U_{i+1}}2
    =d_i\sum_{D\not\ni i}\epsilon_i(D)w(D).
\end{align*}
Here $i\in D$ means that the corresponding edge is present.
For $a_i=2\atan d_i^2$ we have $2(X_i^2-Y_i^2)=Q(a_i;U_i,U_{i+1})$,
where $Q(a;u,v)=[\cos a\,(u^2+v^2)-2uv]/\sin a$. For positive
$a,b$ with $a+b<\pi$,
\begin{align*}
 &Q(a;u,v)+Q(b;v,w)-Q(a+b;u,w)\\
 &\quad=
 \frac{[v\sin(a+b)-u\sin b-w\sin a]^2}{\sin a\sin b\sin(a+b)} .
\end{align*}
Merging consecutive terms gives $\sum X_i^2\ge\sum Y_i^2$ since
$\sum a_i<\pi$ and $Q(\sum a_i;U_1,-U_1)\ge0$. Isolated sites need
no estimate.

\topic{Cancellation along edges}
For a physical edge $e$ with ends $i,j$, adjoining $e$ bijects the
sets in $Y_j$ with those in $X_i$. The sign ratio is constant. Indeed
two sets in $Y_j$ differ by an even set avoiding $e$. Its sign is the
same at both corners, which can be joined along $e$, crossing only
$e$ if necessary. Thus $|X_i|=t_e|Y_j|/(d_i d_j)$, and likewise with $i,j$ interchanged.
For probes we have
\begin{align*}
 |X_b|&\le h_b\E^{-z(v_b)}Z_\varnothing/d_b\quad(b\in I),\\
 X_a&=0,\qquad(a\in O),\\
 |Y_a|&=d_a Z_\varnothing
       \sum_{b\in I}h_b\E^{-z(v_b)} C_{v_a v_b}\quad(a\in O).
\end{align*}
The first bound follows by removing the input probe. In the last sum
all signs agree, since any two sets differ by an even set avoiding
all output probes. From the output corner one can follow its probe
to the reference point around $p_O$ without crossing this difference.

Multiply the local inequalities by $\E^{2z(v)}$ and sum. For a physical edge the hypothesis gives
$\E^{z(v_i)}|X_i|\le\E^{z(v_j)}|Y_j|$ in each direction,
where $v_i,v_j$ are the end sites.
Discard the $Y$ terms of $I$ and divide by $Z_\varnothing^2$ to obtain
\[
 \sum_{a\in O}d_a^2
  \left(\sum_{b\in I}h_b\E^{z(v_a)-z(v_b)} C_{v_a v_b}\right)^2\le A_I .
\]
Cauchy--Schwarz with $h_a/d_a$ proves \eqref{probe}.

\section{Angle bounds for mixed edges}\label{mixed}
We verify the two bounds used in Sec.~\ref{sharp} for an edge
between a pin of cost $x$ and a nonpin of cost $y$. The pin
receives angle $\rho x$, increased by $.015$ for a special neighbor.
Write $R$ for the required tangent at the nonpin.
Without the increment, $\atan R\le\atan(y/\rho)\le y+.18$ by the tangent
to $\atan$ at $3/4$, of slope $.64<\rho$. With the increment use
$\tanh^2 w\le w^2/(1+2w^2/3)$ for $w\ge0$. Indeed,
$v=w/\sqrt{1+2w^2/3}$ satisfies $v'\ge1-v^2$ by convexity of
$(1+u)^{-1/2}$ at zero, with $v(0)=0$.
Hence $R\le y/[(\rho+.015/x)(1+2xy/3)]$.
H\"older's inequality for two summands gives
\begin{align*}
 &(\rho+.015/x)(1+2xy/3)(1+.026/y)\\
 &\quad\ge \left(\sqrt[3]\rho+\sqrt[3]{.00026}\right)^3
 >(.865+.0635)^3>.8 .
\end{align*}
Thus $.8 R\le y+.026$ and the tangent to $\atan$ at $1/2$ gives
$\atan R\le .064+.8R\le y+.09$.
All decimals are exact. The strict constants follow from
$2.71828<\E<2.71829$, $\pi>3.1415$ and the alternating series for
$\atan$ through degree nine for upper bounds. In particular
$a-\atan(1/3)=\atan((3-\E)/(3\E+1))>.03$ and
$\atan(1/2.43)<.3907<\pi/2-1.18$.

\end{document}

\setlength{\abovedisplayskip}{7pt plus 1pt minus 1pt}
\setlength{\belowdisplayskip}{7pt plus 1pt minus 1pt}
\begin{center}
{\sffamily\small\bfseries\color{teal}SUPPLEMENTAL MATERIAL}\\[6pt]
{\large\bfseries Sharp asymptotic bound on the critical temperature\\
of planar Ising ferromagnets}\\[6pt]
Thomas Sch\"urmann\\
\textit{D\"usseldorf, Germany}
\end{center}
\shead{S1.\quad How chain bonds reverse the comparison at degree 96}
\noindent
At $q=96$ the bonds along the medians alone raise $\Tc$ past the conjectured bound [2].
Using the notation and references of the article, we prove
\begin{equation}
 \Tc(G(15))<\Tc(\mathcal A_4)<\Tc(B(15))\le\Tc(\mathcal T(15)).
 \label{eq:result}
\end{equation}
Adding the 14 bonds along each median of $G(15)$ gives $B(15)$. Closing each inner
triangle gives $\mathcal T(15)$ as in Fig.~1(b), hence the last inequality by
Griffiths monotonicity [7,8]. All four maximum degrees equal $6(15+1)=6\cdot 2^4$.

\topic{Independent spins}
For $x=\exp(2J/T)$, the reductions in Sec.~II at $x_1=16/13$ give
\[
 X_{15}(x_1)=\frac{16}{13}\left(\frac{425}{416}\right)^{15}
 <\frac{17}{10}<\sqrt3<\frac{26}{15}<F^{\circ4}(x_1).
\]

\topic{Correlated spins}
For fixed original spins, the chains in $B(15)$ are independent of one another.
Put $K=J/T$, $c=\cosh(2K)$, $t=\tanh K$, and $a=\tanh(2K)$.
For a decorated edge including the original bond, let $X_B$ be the weight for $(++)$
divided by that for $(+-)$. The fields on the chain are $2K$ and zero, respectively.
Expanding the chain bonds as $\cosh K(1+t\sigma_i\sigma_{i+1})$ gives
\begin{equation}
 X_B(x)=x c^{15}\sum_{D\subseteq E(P_{15})}t^{|D|}a^{|\partial D|}.
 \label{eq:chain}
\end{equation}
Here $\partial D$ consists of the odd-degree sites of the edge subset $D$ of the
15-site path. Each such site contributes its mean, $a$ in the numerator and zero
in the denominator. Only the empty set is even on a path. The factors $\cosh K$
cancel, leaving $c^{15}$ from the sites and $x$ from the direct bond.

\topic{Strict comparison}
At $x_0=11/9$ we have $c=101/99$, $t=1/10$, and $a=20/101$.
Keep the empty set and the 14 single edges in Eq.~\eqref{eq:chain}.
With $d=c-1=2/99$, the binomial expansion gives
\begin{equation}
 X_B(x_0)\ge x_0c^{15}(1+14ta^2)
 > x_0(1+15d+105d^2)(1+14ta^2)
 =\frac{15772039}{9089091}>\frac{26}{15}.
 \label{eq:short}
\end{equation}
Four iterations of $F(x)=x^2-x+1$ from Sec.~II give
\begin{equation}
 F^{\circ4}(x_0)=\frac{3114119211381187}{1853020188851841}
 <\frac{17}{10}<\sqrt3<\frac{26}{15}<X_B(x_0).
 \label{eq:separation}
\end{equation}
The triangular critical value is $\sqrt3$ [10]. At $x_1$, $\mathcal A_4$ orders and
$G(15)$ does not. At $x_0$, $B(15)$ orders and $\mathcal A_4$ does not.
The reductions preserve plus order by Appendix~A. Both separations persist on
open intervals. Monotonicity and $T/J=2/\log x$ give
\[
 \frac{\Tc(G(15))}{J}<\frac{2}{\log x_1}<
 \frac{\Tc(\mathcal A_4)}{J}<\frac{2}{\log x_0}<\frac{\Tc(B(15))}{J}.
\]
Restoring the inner triangles proves Eq.~\eqref{eq:result} for a face-to-face triangulation.
\newpage
\shead{S2.\quad Numerical checks and formal verification}
\noindent
Table~\ref{tab:values} gives certified intervals. The comparisons in Secs.~II and S1 are exact.

\begin{table}[h!]
\centering
\caption{Critical temperatures from the exact reductions. Both endpoints in each row
are rounded outwards. The last column gives the value to four decimal places.}
\label{tab:values}
\smallskip
\renewcommand{\arraystretch}{1.2}
\begin{tabular*}{.96\linewidth}{@{\extracolsep{\fill}}lcrrl@{}}
\hline\hline
Lattice & $q$ & Lower bound on $\Tc/J$ & Upper bound on $\Tc/J$ & Rounded\\ \hline
$G(15)$ & 96 & 9.4047880772 & 9.4047880773 & 9.4048\\
$\mathcal A_4$ & 96 & 9.6966849147 & 9.6966849148 & 9.6967\\
$\mathcal T(15)$ & 96 & 10.1643123622 & 10.1643123623 & 10.1643\\[2pt]
$\mathcal A_5$ & 192 & 11.3794040026 & 11.3794040027 & 11.3794\\
$G(31)$ & 192 & 12.5773981055 & 12.5773981056 & 12.5774\\
$\mathcal T(31)$ & 192 & 13.3963851298 & 13.3963851299 & 13.3964\\
\hline\hline
\end{tabular*}
\end{table}

\topic{Face weights}
For the completed triangulations, assign weights $p$ and $r$ to aligned and opposite
spins, respectively, where $x=p/r$. The normalization cancels in the ratio of face weights.
Write $w(s,t)$ for a bond weight. For external spins $u,v$ and a chain of length $k$,
define $b(s)=w(u,s)w(v,s)$. The two partial sums for the last spin satisfy
\begin{equation}
 L_1(s)=b(s),\qquad L_{i+1}(s)=b(s)\sum_{t=\pm1}w(t,s)L_i(t).
\end{equation}
Multiply the three chain weights by the bond weights of the inner triangle and the
original sides, then sum over the eight assignments of the three inner spins.
The weight ratio for $(+++)$ and $(++-)$ equals $\exp(4H)$ and reaches 3 at criticality.
For $\mathcal A_j$ and $G(k)$ the corresponding ratios are $[F^{\circ j}(x)]^2$ and
$[X_k(x)]^2$, respectively.

\topic{Certified intervals}
The scripts use 60 rational bisections on $1\le x\le2$ and verify that the two final
endpoints give ratios strictly below and above 3. To bound $\Tc/J=2/\log x$ at the root,
put $u=(x-1)/(x+1)$. The positive series for $\operatorname{arctanh}u$ gives
\begin{equation}
 0<\frac{\log x}{2}-\sum_{j=0}^{15}\frac{u^{2j+1}}{2j+1}
 \le\frac{u^{33}}{33(1-u^2)}.
\end{equation}
Reciprocation reverses the endpoints. At $x_0=11/9$, the script also checks
Eq.~\eqref{eq:chain} against the transfer sum by enumerating all $2^{14}$ edge subsets.

\topic{Scope of the checks}
Lean~4 verifies both parts of Theorem~1 in \texttt{Polygonal.direct}, using a Peierls
bound for ordering and finite boxes for the upper bound. An axiom audit and a replay in the
same Lean kernel check the formal proof. Separate Lean files verify the degree
identities and rational inequalities for $q=192$ and $q=96$. The geometric
arguments and reductions appear in Sec.~II, Appendix~A, and Sec.~S1.

\topic{Reproduction}
Download the ancillary file \texttt{planar-ising-verification.zip} from arXiv and extract it.
With Python~3.8 or later and Lean~4.34.0 installed, run the following commands in the
extracted \texttt{planar-ising-verification/} directory.
\begin{center}
\begin{tabular}{@{}ll@{}}
\texttt{python3 comparison96.py} & \qquad\texttt{lean Comparison96.lean}\\
\texttt{python3 comparison192.py} & \qquad\texttt{lean Comparison192.lean}
\end{tabular}
\end{center}
\noindent
For Theorem~1, \texttt{README.md} lists the dependencies and commands.
The directory \texttt{logs/} contains the transcripts. The file
\texttt{SHA256SUMS} covers all other files in the verification directory.